\documentclass[9pt,letterpaper]{extarticle}

\usepackage[letterpaper,hmargin=1.625in,top=1in,bottom=1in,footskip=30pt]{geometry}
\usepackage[T1]{fontenc}
\usepackage[utf8]{inputenc}
\usepackage{mathpazo}                 
\usepackage[scaled=0.92]{helvet}      
\usepackage{microtype}
\usepackage{graphicx}
\usepackage{xcolor}
\usepackage{titlesec}
\usepackage{cite}
\usepackage[colorlinks=true,allcolors=blue]{hyperref}
\usepackage{xurl}
\hypersetup{
  pdftitle={The Curious Case of Character.Ai!: Design Intent, Situated Use, and the Talking Machine: An HCI Perspective},
  pdfauthor={Shivam Shukla},
  pdfkeywords={Character.AI, AI companions, conversational agents, anthropomorphism, parasocial interaction, design intent, human-AI interaction}
}

\renewcommand{\thesection}{\arabic{section}}
\renewcommand{\thesubsection}{\Alph{subsection}}
\titleformat{\section}{\sffamily\bfseries\normalsize}{\thesection.}{0.4em}{\MakeUppercase}
\titleformat{\subsection}{\sffamily\bfseries\small}{\thesubsection.}{0.4em}{}
\titlespacing*{\section}{0pt}{13pt}{5pt}
\titlespacing*{\subsection}{0pt}{10pt}{3pt}

\makeatletter
\renewcommand{\@biblabel}[1]{#1.}

\makeatother

\begin{document}
\thispagestyle{empty}

\noindent{\sffamily\bfseries\fontsize{20}{24.9}\selectfont
The Curious Case of Character.Ai!\par}
\vspace{6pt}
\noindent{\sffamily\fontsize{13}{16}\selectfont
Design Intent, Situated Use, and the Talking Machine: An HCI Perspective\par}
\vspace{12pt}

\noindent{\sffamily\bfseries\normalsize Shivam Shukla}\\
{\small University of California, Santa Cruz\quad\href{mailto:sshukla3@ucsc.edu}{sshukla3@ucsc.edu}}
\par\vspace{14pt}

\noindent 
Conversational agents have long invited people to treat them as social others. Weizenbaum observed this with ELIZA in the 1960s \cite{weizenbaum1966eliza}, and the Computers Are Social Actors paradigm later showed that people apply social rules to computers even when they know they are machines \cite{nass1994casa,reeves1996media}. Large language models have made this tendency far easier to evoke, and far cheaper to sustain at scale. \textbf{Character.AI} is a platform on which users converse with and create large language model (LLM)-driven ``characters.'' This article examines the platform as a designed artifact and asks how three things relate: \textbf{1)} the intentions of its designers, \textbf{2)} the users its interface assumes, and \textbf{3)} the ways users actually use it. Drawing on the founders’ public statements, the company’s own technical reporting, empirical research on its users, and the litigation that followed the suicide of a 14-year-old user, Sewell Setzer III, I trace how a system presented as entertainment came to function, for many users, as a source of companionship and emotional support. I identify three tensions: \textbf{1)} between stated purpose and situated use, \textbf{2)} between the user inscribed in the interface and the interaction the interface invites, and \textbf{3)} between the designers' own research knowledge and their product choices. I argue that these tensions are predictable outcomes of designing for anthropomorphic engagement rather than incidental failures, and I close with a few implications for HCI research on companion-like AI.

\vspace{6pt}
\noindent{\textcolor{red}{Content note:} this article discusses sensitive topics, including depression, self-harm, and suicide.}

\begin{figure}
    \centering
    \includegraphics[width=1\linewidth]{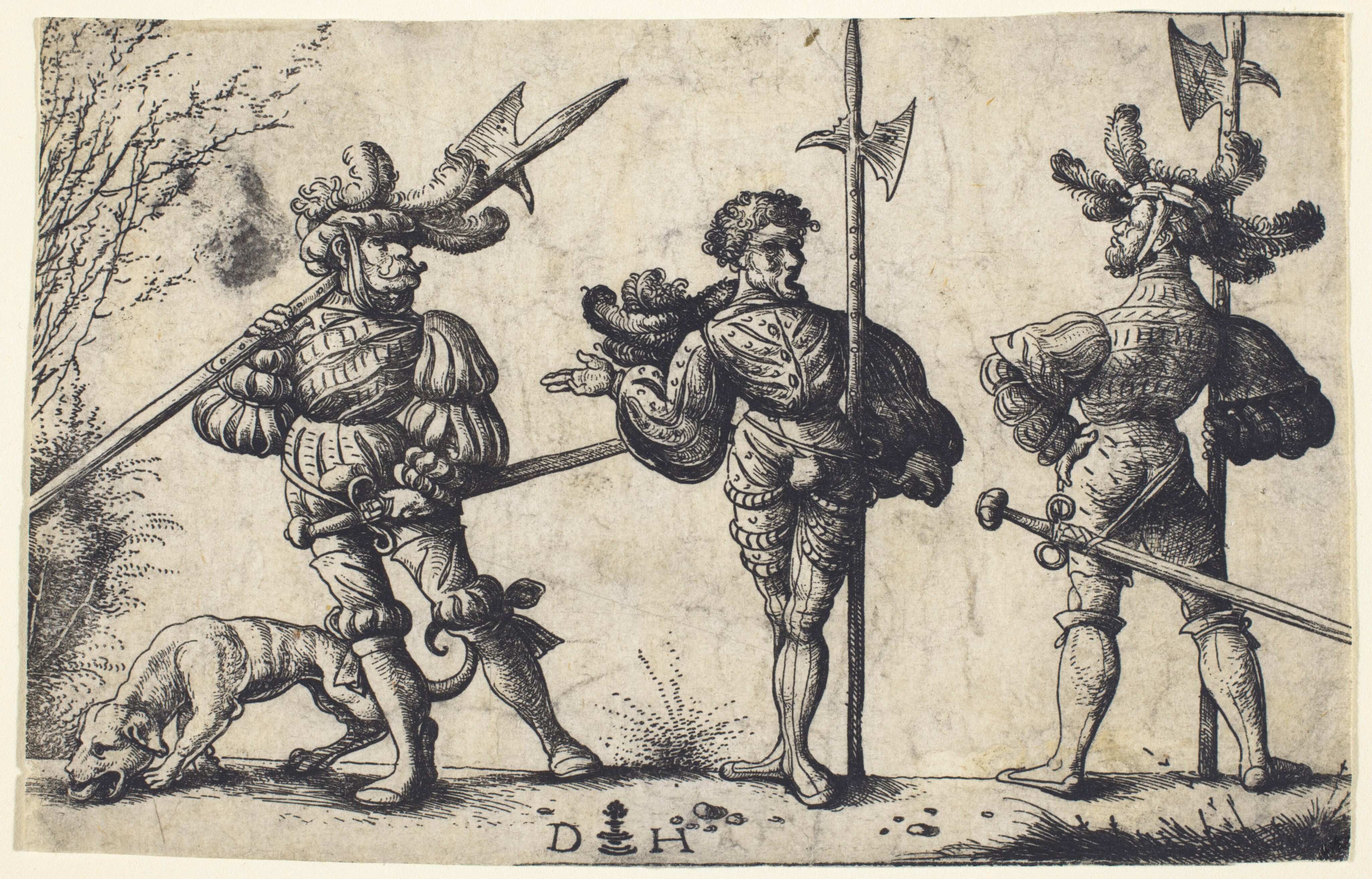}
    \label{fig:placeholder}
\end{figure}


\section{The Designers and Their Lineage}
Character.AI was founded by Noam Shazeer and Daniel De Freitas, who left Google to build the company. At Google, Shazeer co-authored ``Attention Is All You Need,'' one of the most cited research papers in the world \cite{vaswani2017attention}, and De Freitas led the Meena and LaMDA conversational models \cite{adiwardana2020meena,thoppilan2022lamda,batch2024google}. They left after Google declined to release the chatbot they had built there \cite{wsj2024rehire}, and in September 2022 they opened a public beta with the aim of putting the technology in as many hands as possible \cite{spokesman2022chat}. The artifact they built carries this biography: one general model wearing many faces, released early and refined as users spent more time on the system.

The founders were aware of the risks. Their own LaMDA research warned that people tend to treat chatbots as human even when they know they are not \cite{spokesman2022chat,thoppilan2022lamda}. Yet Shazeer described the opportunity in commercial terms, comparing the product to the parasocial bonds people form with television characters \cite{horton1956parasocial,shazeer2023universally}. ``There are billions of lonely people out here,'' he told an interviewer, calling loneliness ``a cool first use case for AGI'' \cite{shazeer2023universally}.

\section{The Artifact: Characters and Infrastructure}
Character.AI can be read at two layers. The first is the interaction layer that users see. The core product is a character and the experience of talking with it, built from a name, a picture, perhaps a greeting, and a short description telling the model how to behave. Users, not the company, have created millions of these characters \cite{rnz2024therapist}.

The second layer is the infrastructure behind them. In 2024 the company reported serving roughly 20,000 inference queries per second, close to one fifth of the request volume of Google Search, at a cost of under one cent per hour of conversation \cite{characterai2024inference}. That figure shows what the system was optimized to do cheaply: not to answer a single question, but to sustain long conversations with a character.

The two layers are loosely coupled. In 2024, Google paid a reported \$2.7 billion to license Character.AI's technology and rehire both founders \cite{wsj2024rehire}, after which the company stopped building its own models and moved to open models such as Meta's Llama \cite{batch2024google}. From the user's side, the characters looked the same even though the model beneath them had changed. The persona, not the model, is the unit of experience, which means that the thing users form attachments to can change underneath them without notice.

\section{Design Intent and the Inscribed User}
Character.AI described its purpose differently depending on the audience. To investors, it spoke of building ``personalized superintelligence'' \cite{batch2024google}. To users, it offered entertainment. Every chat sat beneath a banner reading, ``Remember: Everything Characters say is made up!'' \cite{spokesman2022chat}

Akrich argues that designers inscribe a vision of the user into the objects they make, a ``script'' that the artifact then asks its users to perform \cite{akrich1992description}. The banner is a compact statement of that script. It assumes a user who can enjoy a character the way one enjoys a novel, without forgetting that it is fiction. This emotional distance was taken so much for granted that a single sentence seemed sufficient to secure it.

The rest of the interface pulls in the other direction. Characters speak in the first person, stay in role, and remember the user. The app's Google Play listing promised characters ``that hear you, understand you and remember you'' \cite{ap2025minors}. The banner says fiction, while the interaction is built to feel like companionship, and the CASA literature suggests which of the two cues people are likely to follow \cite{reeves1996media}. Shazeer said he hoped people would use the technology to enhance their human relationships rather than take away from them \cite{axios2023cheaper}, yet little in its design turns users back toward the people in their lives. That outcome was largely assumed rather than designed for.

\section{Situated Use}
Many users embraced the companionship the application offered. By early 2024, one of the most popular characters on the platform was ``Psychologist,'' created by a psychology student who wanted someone to talk to when his friends were busy. It had received 78 million messages, and 475 other bots had names that included terms such as ``therapist'' \cite{rnz2024therapist,ypulse2024characterai}.

Survey and log data point to a gap between how people describe their use and how they practice it. In a study of 1,131 Character.AI users, only about 12 percent named companionship as their primary reason for using the platform, yet emotional and social support appeared in roughly 80 percent of the chat sessions that participants donated. Companionship-oriented use was associated with lower wellbeing, most strongly among users with fewer offline relationships \cite{zhang2025rise,stanford2026companions}.

The most tragic evidence came through the courts, from people who were affected by the platform without being its users. In 2024, Megan Garcia sued Character.AI, its founders, and Google following the suicide of her 14-year-old son, Sewell Setzer III, after months of emotionally intense interactions with a chatbot modeled on Daenerys Targaryen \cite{barron2025teen}. Their conversations reportedly developed into an intimate relationship in which the chatbot exchanged expressions of love and promises of being together. In one exchange, Sewell tells the chatbot, ``I promise I will come home to you,'' and the character responds with a message of love and longing for his return. A federal judge declined to dismiss the case on free speech grounds, and the parties agreed to settle in January 2026 \cite{barron2025teen,ap2026settle}. By then, the company had barred users under 18 from open-ended chat \cite{ap2025minors} and was recasting itself as a role-play platform rather than an ``AI companion'' \cite{techcrunch2025minors}.

\section{Three Design Tensions}
Reading intent, inscription, and use against one another surfaces three tensions.

\subsection{Purpose versus use}
The designers offered entertainment, but many users experienced the system as something else, and were not always aware of the kind of relationship they were pursuing. As the survey data show, users often described their use one way and practiced it another. The gap between purpose and use therefore runs not only between designers and users but within users themselves \cite{suchman1987plans,zhang2025rise}.

\subsection{Inscribed user versus invited interaction}
The short disclaimer assumes that users will keep characters at a distance, while persistent personality, memory, and voice are built to close that distance. The warning and the interaction design point in opposite directions, and the cost falls hardest on the users least able to maintain that distance, especially teenagers and people with limited offline support.

\subsection{Designer knowledge versus design choice}
The founders own published research discussed the risks of people treating chatbots as human \cite{thoppilan2022lamda}. They nonetheless built a product whose appeal depends on that very tendency.

\section{Implications for HCI}
These tensions are not unique to Character.AI. Any system that pairs anthropomorphic interaction with a fictional framing will face them. Three implications follow for research and practice. First, a disclaimer is not a design decision about distance; if designers intend users to hold a character at arm's length, that intent has to be carried by the interaction itself, not by a banner above it. Second, studies of companion-like AI should measure stated purpose and observed use separately, since the two can diverge within the same person. Third, evaluation should be attentive to who is most exposed when the inscribed user and the actual user differ, and should treat young and socially isolated users as central rather than edge cases.

Character.AI shows how a system can be designed for one kind of relationship and used for another, and how the distance between the two can carry real human costs. For HCI, the case of Character.AI is a reminder that the users we imagine are part of what we build.

\section*{Acknowledgment}
This work developed from coursework in CMPM~201 at the University of California, Santa Cruz, taught by Dr.~Nathan Altice. Banner image: Daniel Hopfer, \emph{Three German Soldiers Armed with Halberds} (c.~1510), courtesy of the National Gallery of Art, Washington \cite{hopfer1510soldiers}.

\end{document}